# Intrinsically stretchable radiofrequency carbon nanotube transistors and integrated circuits

Yuya Nishio[1], Donglai Zhong[2], Rohith Soman[1], Jaeyong Ahn[2], Kyun Kyu Kim[2], Jeong-kyu Kim[1], Jerika Chiong[2], Hao Lyu[2], Hyukmin Kweon[2], Myeong-ho Kim[2,3], Muhammad Khatib[2], Jeffrey B.-H. Tok[2], Srabanti Chowdhury[1], Boris Murmann[4] & Zhenan Bao[2*]

[1]Department of Electrical Engineering, Stanford University; Stanford, CA 94305, USA.

[2]Department of Chemical Engineering, Stanford University; Stanford, CA 94305, USA.

[3]Samsung Display; Yongin 17113, South Korea.

[4]Department of Electrical and Computer Engineering, University of Hawai’i at Mānoa, Honolulu, HI, USA.

*Corresponding author. Email: zbao@stanford.edu

**Abstract:** Energy-efficient, wireless skin electronics that integrate with biological tissues are critical for health monitoring, neural interfaces, and soft robotics. However, rigid electronics are mechanically incompatible with soft systems, whereas intrinsically stretchable devices have shown orders-of-magnitude lower performance. Here we report the first intrinsically stretchable transistors and integrated circuits operating in both ultra-low-power subthreshold and radiofrequency regimes. Enabled by materials and process design that realizes a dual-gate transistor architecture with improved electrostatic control and reduced contact resistance, our transistors are shifted from a contact-resistance-dominated to a channel-resistance-dominated regime, fully unlocking the channel scaling power down to submicron. These advances enable 110-mV picowatt-level logics, ring oscillators with 26.3-MHz switching frequencies meeting RFID requirements, and the first stretchable radiofrequency transistors with extrinsic/intrinsic cutoff frequencies beyond 536 MHz/1.2 GHz.

**Main Text:** Skin-like soft electronic devices enable seamless integration with living organisms and the environment (*1*), supporting applications such as continuous health monitoring (*2, 3*), neural interfaces (*4-6*) and soft robotics (*7-9*). Intrinsically stretchable electronics provide mechanical compatibility beyond rigid and flexible platforms (*10, 11*). While rigid transistors have driven remarkable advances in energy-efficient computing and today’s artificial intelligence revolution, they remain fundamentally limited for bio-integrated systems (*12*). Even ultrathin flexible electronics remain mechanically mismatched with biological tissues and can trigger inflammatory responses under chronic wear or implantation (*8, 13, 14*).

Despite a decade of advances, intrinsically stretchable transistors and circuits are yet to meet the stringent performance metrics required for real-world low-power wireless systems (*1*). Although recent carbon nanotube (CNT)-based stretchable transistors have improved on-current and speed, their performance remains fundamentally constrained by weak electrostatic control, large contact resistance, limited intrinsic gain, and parasitic capacitances (*15*). As a result, switching frequencies remain in the MHz-range and they require relatively high supply voltages, precluding their use in critical applications including wireless communication and low-power biosignal amplification. At the core of this limitation is a contact-dominant transport regime, in which geometric scaling alone no longer improves device performance (**Fig. 1A**).

Here we overcome this longstanding bottleneck by introducing a dual-gate device strategy that lowers contact resistance, thereby fully unlocking the power of submicron scaling. Crucially, the dual-gate effect is not simply additive: beyond strengthening gate control and tuning threshold voltage, we discover that it synergistically enhances channel transport and lowers contact resistance through electrostatic contact doping. This enables record performance at both the device and circuit levels (**Fig. 1B**). The transistors exhibit subthreshold swings (SS) as low as 67 mV $dec^{-1}$, approaching the 60 mV $dec^{-1}$ thermionic emission limit at 300 K, which is critical to enable ultra-low-voltage and energy-efficient stretchable ICs. Combined with reduced contact resistance and submicron channel length, we demonstrate the first intrinsically stretchable submicron transistors with on-currents up to 94 $\mu A\ \mu m^{-1}$ at $V_{DS} = V_{GS} = -5$ V and peak transconductance exceeding 22 $\mu S\ \mu m^{-1}$ at $V_{DS} = -5$ V, comparable to state-of-the-art flexible devices (*16-19*) and far surpassing previous stretchable counterparts (*10, 15, 20, 21*). Building on this platform, we demonstrate subthreshold inverters operating at 200 mV with voltage gain > 60, and ring oscillators (ROs) with stage switching frequencies > 13.56 MHz, meeting the operational threshold for RFID communication. Finally, we present the first intrinsically stretchable RF transistors with intrinsic and extrinsic cutoff frequency above 1.2 GHz and 536 MHz, respectively. Collectively, these advances establish a new paradigm of high-speed, low-power skin-conformal electronics, unlocking practical opportunities in wireless biosensing, wearable communication, and soft robotics.

A central challenge in the development of intrinsically stretchable transistors is achieving high electrical performance at short channel lengths without compromising monolithic, wafer-scale integration and stretchability (**Fig. 1C-E**). Early demonstrations relied on shadow-mask patterning, suffering from poor resolution, manual transfer steps with limited yield and scalability, hence ultimately constraining device density, electrical performance, and circuit complexity (*10*). Photo-patternable materials and photolithography-based processes improved alignment precision and wafer-scale compatibility, yet mostly demonstrated with materials having poor current injection and low mobility, leaving contact resistance and electrostatic control unresolved (*20*). More recently, photolithographically patterned intrinsically stretchable CNT transistors achieved substantially improved performance, but still exhibited high contact resistance, low output resistance, and insufficient gate coupling, especially at short channel lengths, restricting their applicability to low-power subthreshold logic and RF operation (*15, 22*). Thus, realizing intrinsically stretchable transistors that simultaneously deliver high on-state current, large transconductance, steep SS, low operating voltage, and RF capability remained a daunting challenge (**Fig. 1F**).

## Intrinsically stretchable dual-gate transistor material selection and fabrication process design

To overcome these limitations, we developed materials and fabrication processes to realize a dual-gate CNT transistor architecture with scaled capacitance equivalent thickness (CET) < 18.3 nm in a soft, photolithographically patternable stack (**Fig. 2A**). The active channel consists of a semiconducting CNT network embedded between a high-κ bottom-gate dielectric and a thin low-κ interfacial layer to suppress interfacial trap states while capped with a high-κ top-gate dielectric to maximize vertical gate electrostatic control. The bottom gate employs a double network of poly(3,4-ethylenedioxythiophene) polystyrene sulfonate (PEDOT:PSS) and poly(ethylene glycol)-block-poly(propylene glycol)-block-poly(ethylene glycol) diacrylate (PEG-PPG-PEG-DA or P123-DA) to provide a smooth surface and low leakage through thin gate dielectrics. Metallic CNTs (m-CNTs) coated with a thin Pd layer serve as source/drain electrodes, leveraging the high aspect ratio of m-CNTs for charge percolation and improved carrier injection, while Pd enhances work function alignment.

The top gate is comprised of eutectic gallium-indium (EGaIn), which allows high electrical conductivity (*23*) and also functions as a global interconnect, reducing fabrication complexity. EGaIn also serves as an effective encapsulation layer that markedly improves bias stability (**Fig. 2D**). CNT transistors are highly sensitive to oxygen and moisture, which introduce trap states and cause threshold-voltage shifts and current instability (*24*). Stretchable elastomeric materials generally provide poor encapsulation, making stability a longstanding bottleneck for stretchable CNT transistors (*25*). To suppress parasitic capacitance introduced by the top gate, an additional low-κ styrene–butadiene–styrene copolymer (SBS) spacer is patterned above the source/drain electrodes. We found that this dual-gate configuration not only strongly modulates the channel potential but also simultaneously induces electrostatic contact doping at the source and drain, thereby reducing Schottky barriers and significantly lowering contact resistance (**Fig. 2B, C**). Importantly, the entire fabrication process is compatible with wafer-scale integration and supports sub-micrometer channel lengths, enabling high-performance, high-density (700,000 transistors $cm^{-2}$) intrinsically stretchable ICs.

## Impact on gate-capacitance and effective contact resistance for channel length scaling

We next examine the impact of gate-capacitance scaling on transistor performance. Previously, intrinsically stretchable transistors have relied on thick, low-κ elastomeric dielectrics that severely limit gate electrostatic control, resulting in poor SS, low transconductance and on-current, and high-power consumption. Nitrile butadiene rubber (NBR) has emerged as a promising high-κ stretchable dielectric and has been integrated into both organic (*21*) and CNT (*15*) stretchable transistors. However, prior implementations typically used NBR layers ~300 nm thick, corresponding to an equivalent oxide thickness (EOT) of ~60 nm estimated from dielectric constant and thickness (*15, 21*). Such a large EOT constrains gate-channel coupling and provides insufficient electrostatic control, particularly at short channel lengths. SS, transconductance, and on-current all strongly correlate with gate capacitance (EOT/CET), underscoring the importance of dielectric scaling. Strong gate coupling is also essential for suppressing drain-induced barrier lowering (DIBL). None of the previously reported dielectric stacks achieved EOT values < 60 nm. Although aggressively thinning the NBR dielectric could in principle reduce EOT, thickness below 200 nm resulted in severe gate leakage (*15*). The dual-gate structure resolves this trade-off by effectively doubling the gate capacitance without reducing dielectric thickness, thereby relaxing the dielectric-thickness requirements while maintaining strong electrostatic control. We determine CET directly from C-V measurements, which capture all capacitive contributions and enable rigorous reporting and benchmarking of device performance. This design achieves CET of 18.3 nm while maintaining gate leakage currents $< 10^{-13}$ A $\mu m^{-1}$.

To evaluate the effect of dual-gating structure on effective contact resistance, which includes both the resistance both from intrinsic drain/source and semiconductor contact resistance and extrinsic parasitic resistance due to fringe field through the parasitic capacitance at the both edges of the gate-source and gate-drain overlap regions, we characterize and compare three transistor configurations using a modified transmission line method (TLM) structure: bottom-gate only, top-gate only, and dual-gate operation (both top and bottom gates are biased at the same gate voltage). This experimental design allows us to isolate the contributions of each gate. As shown in **Fig. 2E**, both channel and effective contact resistances are substantially reduced under dual-gate operation. Channel resistance decreases primarily through doubling the gate capacitance by the dual-gate structure, enhancing gate-channel coupling and suppressing electrostatic shielding. The resulting stronger electrostatic control increases carrier density in the CNT channel, thereby reducing effective channel resistance and improving transport. Additionally, the effective contact resistance is substantially reduced for the dual-gate structure to below 36 kΩ·μm at an overdrive voltage of 4 V, representing more than an order-of-magnitude improvement over prior report on bottom-gate structure (*15*) and critical for short-channel device performance. We attribute it to a reduced parasitic resistance due to better electrostatic control by dual-gate allowing fringe field extending more into contact regions. Notably, the reduction in the effective contact resistance is more pronounced than that in channel resistance. Importantly, electrostatic contact-doping enabled by a dual-gate structure offers high integration capability and superior robustness than chemical contact doping approaches, which are often unstable under high temperatures and chemically harsh fabrication processes.

## Substantial improvements in transistor characteristics

Enhanced gate control leads to substantial improvements in switching characteristics. Under dual-gate operation, SS approached the thermionic emission limit, reaching 67 mV $dec^{-1}$ (**Fig. 2F**). Together with channel-length scaling, this enhanced gate coupling enables record-setting performance among intrinsically stretchable devices. At a channel length of 1 μm, the transistors delivered average on-currents of 27.4 μA $\mu m^{-1}$ with maxima up to 40.2 μA $\mu m^{-1}$, and average peak transconductance of 7.9 μS $\mu m^{-1}$, with maxima of 12.5 μS $\mu m^{-1}$ (**Fig. 2G, H**). These values are 47 and 28 times higher than the previous best for intrinsically stretchable transistors (*15*), respectively, and on par with state-of-the-art flexible TFTs. These improvements arise from the reduction of both channel and contact resistance. The measured field-effect mobility reached 20 $cm^2$ $V^{-1}$ $s^{-1}$ under dual-gate operation and remains > 13 $cm^2$ $V^{-1}$ $s^{-1}$ even at 1 μm channel length (**Fig. 2I**), consistent with simulations showing that mobility > 10 $cm^2$ $V^{-1}$ $s^{-1}$ in short-channel devices requires contact resistance < 100 $k\Omega \cdot \mu m$ (*15*). The devices also exhibited negligible gate leakage (< 100 fA $\mu m^{-1}$) and hysteresis as low as 4.9 mV. We benchmarked successive generations of intrinsically stretchable transistors using intrinsic delay and energy-delay product (EDP), two key figures-of-merit for speed and energy efficiency. Remarkably, both metrics improved by more than two orders-of-magnitude relative to the most recent report of high-performance stretchable CNT transistors (**Fig. 2J**). Furthermore, because the architecture is composed entirely of soft and stretchable materials, devices retain stable operation under uniaxial strains up to 75%. They also preserved performance after repeated cycling to 50% strain for 1,000 cycles, as well as under additional mechanical deformations including poking, biaxial stretching, and twisting (**Fig. 2K**). Collectively, these advances highlight the pivotal role of vertical electrostatics in simultaneously enhancing channel transport and contact injection, establishing intrinsically stretchable CNT transistors with steep switching, high speed, and unprecedented energy efficiency.

## Intrinsically stretchable subthreshold ICs

With these device-level improvements in both the on- and off-states, we next designed intrinsically stretchable inverters that combine high voltage gain with ultra-low power operation. Such characteristics are essential for bio-integrated amplifiers, which must faithfully transduce weak biosignals under stringent power constraints. In this context, subthreshold operation with high intrinsic gain is indispensable for minimizing power consumption while preserving signal fidelity (*26*). We optimized the pseudo-CMOS inverter design by analytically and experimentally maximizing voltage gain. High gain requires the simultaneous maximization of transconductance and output resistance, i.e., intrinsic gain, which is enabled by the superior electrostatic control of the dual-gate CNT architecture. Systematic measurements across the subthreshold, linear, and saturation regimes reveal that the subthreshold region yields the highest intrinsic gain while maintaining minimal power consumption, making it ideal for energy-efficient circuit operation (**Fig. 3A-C**). This regime dependence reflects distinct mechanisms limiting output resistance: channel length modulation (CLM) dominates in the saturation regime, whereas DIBL limits the subthreshold regime (**Fig. 3D, E**). Our dual-gate design effectively suppresses DIBL through strong vertical gate-channel coupling, yielding intrinsic gain values > 1,000, several orders of magnitude higher than those of previous intrinsically stretchable devices and comparable to leading flexible and rigid technologies (**Fig. 3F**).

The supply voltage of logic gates is primarily dictated by transistor SS (*27*). With a record-low SS of 67 mV $dec^{-1}$, our CNT transistors are ideally suited for low-voltage subthreshold circuit design. Accordingly, the inverters operate reliably at supply voltages down to 200 mV, with voltage gains > 60 and sufficient noise margin (**Fig. 3G**). Owing to the steep SS, the supply voltage can be further reduced to 110 mV while still maintaining positive noise margins, representing a record-low among flexible and stretchable inverters, and approaching state-of-the-art rigid implementations. Remarkably, their performance matches or surpasses state-of-the-art rigid inverters despite being fully stretchable (**Fig. 3H**). Static and dynamic power consumption are reduced to 5.2 pW and 164.8 pW, respectively, again orders of magnitude below prior stretchable inverters and competitive with the best flexible ICs. Stable inverters operation is preserved under tensile strain at 200 mV, confirming both electrical and mechanical robustness.

Statistical analysis further demonstrated a fabrication yield of 93% for 56 inverters at 300 mV, corresponding to a transistor yield above 98% out of 224 transistors (**Fig. 3I**). This yield matches previous reports of bottom-gate intrinsically stretchable CNT transistors (*15*), indicating that the dual-gate architecture does not compromise integration capability or device yield, while enabling drastic performance improvement. Importantly, the inverter footprint is only 3,600 $\mu m^2$, nine times smaller than the smallest previously reported stretchable inverters (*15*). This unprecedented combination of compact footprint, ultra-low operating voltage, and high gain brings intrinsically stretchable circuits into the regime of biological dimensions and energy budgets. Together, these advances overcame the long-standing limitations of stretchable inverters, e.g., low gain, high supply voltage, and large footprint, establishing a practical and scalable foundation for low-power logic and biosignal amplification in skin-conformal electronics.

## Intrinsically stretchable ICs operating above RFID carrier frequency

To further benchmark circuit-level performance, we fabricated and tested ROs based on these inverters (**Fig. 3J**). Leveraging the steep SS of the dual-gate CNT transistors, the ROs operate reliably at supply voltage as low as 0.3 V, with an oscillation frequency of 932.8 Hz, representing the lowest operating voltage reported for any flexible (*17, 28-35*) or stretchable (*15, 36*) ROs (**Fig. 3K**). This low-voltage operation is enabled by the excellent on–off current ratio preserved even at reduced supply voltages, ensuring robust switching and sufficient noise margins. Beyond low-voltage operation, the ROs achieved stage-delay frequencies exceeding 13.56 MHz at 4 V, surpassing the critical threshold for near-field communication (NFC) and high-frequency RFID systems (**Fig. 3L-N**). This milestone marks the first intrinsically stretchable circuit to demonstrate RF-relevant operation, overcoming the long-standing low-MHz ceiling of earlier devices. Notably, this performance is now on par with state-of-the-art flexible ROs (*17, 28-35*), yet is achieved here in a fully stretchable, skin-like platform.

## The first intrinsically stretchable radiofrequency transistors

We next characterize the RF performance of the intrinsically stretchable dual-gate CNT transistors. Achieving high transconductance and minimizing parasitic effects is essential for RF operation yet has remained challenging in stretchable platforms because of high contact resistance, thick EOT, low field-effect mobility, and large device geometries, particularly channel lengths and gate-source/drain overlaps. To address these limitations, we fabricated sub-micrometer channel RF transistors with carefully engineered electrostatics and dielectric interfaces. As shown schematically in **Fig. 4A**, low-κ spacers are introduced between the top gate and source/drain electrodes to suppress parasitic capacitances, while ground–signal–ground (GSG) pads enable reliable high-frequency probing. Representative AFM and SEM images of a 700 nm channel device are shown in **Fig. 4B** and **4C**, respectively.

DC measurements confirm device characteristics, including an on-state current of 94 $\mu A\ \mu m^{-1}$ and a peak transconductance of 22 $\mu S\ \mu m^{-1}$ at $V_{DS} = -5$ V (**Fig. 4D**). This represents the first intrinsically stretchable transistors to reach transconductance values comparable to state-of-the-art flexible transistors (**Fig. 4E**). The total device resistance is reduced to 58 $k\Omega \cdot \mu m$ (**Fig. 4F**), more than an order of magnitude lower than that of previous stretchable transistors (*10, 15, 20, 21*), while both transconductance and on-current scale favorably with decreasing channel length. These results establish a new performance baseline for intrinsically stretchable RF transistors, suggesting possibilities for GHz-class operation.

We next assess high-frequency performance through S-parameter analysis. The current gain ($|h_{21}|$) exhibits the expected -20 dB $dec^{-1}$ roll-off, with a unity-gain point corresponding to extrinsic cutoff frequency of $f_{T,ext}$ = 536 MHz (**Fig. 4G**). This value agrees well with the operating frequencies of our ROs and confirmed reliable performance above the 13.56 MHz threshold required for RFID communication. As expected, $f_{T,ext}$ and $f_{max,ext}$ scaled with decreasing channel length, consistent with the improvement in $g_m$.

To evaluate the intrinsic high-frequency limits, we performed de-embedding analysis to remove parasitic contributions outside the channel. The intrinsic cutoff frequency reaches $f_{T,int}$ = 1.2 GHz, representing the first demonstration of GHz-class RF potential of an intrinsically stretchable transistor (**Fig. 4G-I**). This exceptional RF performance arises from the synergistic design of the dual-gate CNT transistors: short channels enhance $g_m$, low-κ spacers suppress parasitics, and dual-gate electrostatics reduce contact resistance through electrostatic contact doping. Together, these advances deliver the first $f_T$ and $f_{max}$ values for intrinsically stretchable transistors, comparable to previously reported flexible RF transistors (*37-46*), meeting and even surpassing the requirements for near-field wireless communication and RF signal processing (**Fig. 4J**).

## Conclusion

This work represents a new milestone for stretchable electronics. For the first time, extrinsic and intrinsic cutoff frequencies of 536 MHz and 1.2 GHz are achieved in a stretchable platform, bridging the long-standing gap between mechanical compliance and high-frequency electronic functionality. While prior intrinsically stretchable devices were limited to static switching or low-frequency operation, our dual-gate CNT transistors combine enhanced electrostatic control, reduced effective contact resistance, and steep SS to operate across RF, subthreshold, and logic regimes. Together with ultra-low-voltage inverters and ROs operating above the RFID carrier threshold, this platform provides a viable foundation for fully integrated skin-conformal systems capable of untethered wireless communication, biosignal amplification, and in situ computation, thus ushering in the next generation of high-performance stretchable electronics.

# References and Notes

1. Y. Nishio *et al.*, Intrinsically stretchable transistors and integrated circuits. *Nature Reviews Electrical Engineering* **2**, 715–735 (2025).
2. C. Chen, S. Ding, J. Wang, Digital health for aging populations. *Nature Medicine* **29**, 1623–1630 (2023).
3. Y. Wang *et al.*, Skin bioelectronics towards long-term, continuous health monitoring. *Chemical Society Reviews* **51**, 3759–3793 (2022).
4. P. Li, S. Kim, B. Tian, Beyond 25 years of biomedical innovation in nano-bioelectronics. *Device* **2**, 100401 (2024).
5. S. P. Lacour, G. Courtine, J. Guck, Materials and technologies for soft implantable neuroprostheses. *Nature Reviews Materials* **1**, 16063 (2016).
6. X. Tang, H. Shen, S. Zhao, N. Li, J. Liu, Flexible brain–computer interfaces. *Nature Electronics* **6**, 109–118 (2023).
7. T. Sekitani, T. Someya, Stretchable, Large-area Organic Electronics. *Advanced Materials* **22**, 2228–2246 (2010).
8. J. A. Rogers, T. Someya, Y. Huang, Materials and Mechanics for Stretchable Electronics. *Science* **327**, 1603–1607 (2010).
9. T. Someya, Z. Bao, G. G. Malliaras, The rise of plastic bioelectronics. *Nature* **540**, 379–385 (2016).
10. S. Wang *et al.*, Skin electronics from scalable fabrication of an intrinsically stretchable transistor array. *Nature* **555**, 83–88 (2018).
11. S. Wang, J. Y. Oh, J. Xu, H. Tran, Z. Bao, Skin-Inspired Electronics: An Emerging Paradigm. *Accounts of Chemical Research* **51**, 1033–1045 (2018).
12. D. Boufidis, R. Garg, E. Angelopoulos, D. K. Cullen, F. Vitale, Bio-inspired electronics: Soft, biohybrid, and “living” neural interfaces. *Nature Communications* **16**, 1861 (2025).
13. Y. Jiang *et al.*, Wireless, closed-loop, smart bandage with integrated sensors and stimulators for advanced wound care and accelerated healing. *Nature Biotechnology* **41**, 652–662 (2023).
14. D.-H. Kim *et al.*, Epidermal Electronics. *Science* **333**, 838–843 (2011).
15. D. Zhong *et al.*, High-speed and large-scale intrinsically stretchable integrated circuits. *Nature* **627**, 313–320 (2024).
16. C. Zysset *et al.*, IGZO TFT-Based All-Enhancement Operational Amplifier Bent to a Radius of 5 mm. *IEEE Electron Device Letters* **34**, 1394–1396 (2013).
17. H. Zhang *et al.*, High-Performance Carbon Nanotube Complementary Electronics and Integrated Sensor Systems on Ultrathin Plastic Foil. *ACS Nano* **12**, 2773–2779 (2018).
18. J. Tang *et al.*, Flexible CMOS integrated circuits based on carbon nanotubes with sub-10 ns stage delays. *Nature Electronics* **1**, 191–196 (2018).
19. Y. Wang *et al.*, Sub–180-nanometer-thick ultraconformable high-performance carbon nanotube–based dual-gate transistors and differential amplifiers. *Science Advances* **10**, eadq6022 (2024).
20. Y.-Q. Zheng *et al.*, Monolithic optical microlithography of high-density elastic circuits. *Science* **373**, 88–94 (2021).
21. W. Wang *et al.*, Neuromorphic sensorimotor loop embodied by monolithically integrated, low-voltage, soft e-skin. *Science* **380**, 735–742 (2023).
22. D. Zhong *et al.*, Design Considerations and Fabrication Protocols of High-Performance Intrinsically Stretchable Transistors and Integrated Circuits. *ACS Nano* **18**, 33011–33031 (2024).

23. M. D. Dickey, Stretchable and Soft Electronics using Liquid Metals. *Advanced Materials* **29**, 1606425 (2017).
24. W. Kim *et al.*, Hysteresis Caused by Water Molecules in Carbon Nanotube Field-Effect Transistors. *Nano Letters* **3**, 193–198 (2003).
25. P. Le Floch, S. Meixuanzi, J. Tang, J. Liu, Z. Suo, Stretchable Seal. *ACS Applied Materials & Interfaces* **10**, 27333–27343 (2018).
26. A. P. Chandrakasan, S. Sheng, R. W. Brodersen, Low-Power Cmos Digital Design. *Ieice T Electron* **E75c**, 371–382 (1992).
27. S. Salahuddin, K. Ni, S. Datta, The era of hyper-scaling in electronics. *Nature Electronics* **1**, 442–450 (2018).
28. D. Zhao, D. A. Mourey, T. N. Jackson, Fast Flexible Plastic Substrate ZnO Circuits. *IEEE Electron Device Letters* **31**, 323–325 (2010).
29. Y.-H. Kim *et al.*, Flexible metal-oxide devices made by room-temperature photochemical activation of sol–gel films. *Nature* **489**, 128–132 (2012).
30. J. W. Borchert *et al.*, Flexible low-voltage high-frequency organic thin-film transistors. *Science Advances* **6**, eaaz5156 (2020).
31. N. Li *et al.*, Large-scale flexible and transparent electronics based on monolayer molybdenum disulfide field-effect transistors. *Nature Electronics* **3**, 711–717 (2020).
32. D.-M. Sun *et al.*, Mouldable all-carbon integrated circuits. *Nature Communications* **4**, 2302 (2013).
33. D.-m. Sun *et al.*, Flexible high-performance carbon nanotube integrated circuits. *Nature Nanotechnology* **6**, 156–161 (2011).
34. L. Xiang *et al.*, Low-power carbon nanotube-based integrated circuits that can be transferred to biological surfaces. *Nature Electronics* **1**, 237–245 (2018).
35. G. Long *et al.*, Carbon nanotube-based flexible high-speed circuits with sub-nanosecond stage delays. *Nature Communications* **13**, 6734 (2022).
36. W. Wang *et al.*, Strain-insensitive intrinsically stretchable transistors and circuits. *Nature Electronics* **4**, 143–150 (2021).
37. Y. Lan *et al.*, High-Temperature-Annealed Flexible Carbon Nanotube Network Transistors for High-Frequency Wearable Wireless Electronics. *ACS Applied Materials & Interfaces* **12**, 26145–26152 (2020).
38. N. Chimot *et al.*, Gigahertz frequency flexible carbon nanotube transistors. *Applied Physics Letters* **91**, (2007).
39. C. Wang *et al.*, Extremely Bendable, High-Performance Integrated Circuits Using Semiconducting Carbon Nanotube Networks for Digital, Analog, and Radio-Frequency Applications. *Nano Letters* **12**, 1527–1533 (2012).
40. T. Takahashi *et al.*, Parallel Array InAs Nanowire Transistors for Mechanically Bendable, Ultrahigh Frequency Electronics. *ACS Nano* **4**, 5855–5860 (2010).
41. H.-Y. Chang *et al.*, Large-Area Monolayer MoS2 for Flexible Low-Power RF Nanoelectronics in the GHz Regime. *Advanced Materials* **28**, 1818–1823 (2016).
42. Q. Gao *et al.*, Scalable high performance radio frequency electronics based on large domain bilayer MoS2. *Nature Communications* **9**, 4778 (2018).
43. Q. Hu *et al.*, Ultrashort 15-nm flexible radio frequency ITO transistors enduring mechanical and temperature stress. *Science Advances* **8**, eade4075 (2022).
44. M. Wang *et al.*, in *2019 IEEE International Electron Devices Meeting (IEDM)*. (2019), pp. 8.2.1–8.2.4.
45. N. Münzenrieder, G. Cantarella, L. Petti, Fabrication and AC Performance of Flexible Indium-Gallium-Zinc-Oxide Thin-Film Transistors. *ECS Transactions* **90**, 55 (2019).

46. N. Münzenrieder *et al.*, Focused ion beam milling for the fabrication of 160 nm channel length IGZO TFTs on flexible polymer substrates. *Flexible and Printed Electronics* **5**, 015007 (2020).
47. H. H. Choi, K. Cho, C. D. Frisbie, H. Sirringhaus, V. Podzorov, Critical assessment of charge mobility extraction in FETs. *Nature Materials* **17**, 2–7 (2018).
48. M. S. Fuhrer, J. Hone, Measurement of mobility in dual-gated MoS2 transistors. *Nature Nanotechnology* **8**, 146–147 (2013).
49. L. Cai, S. Zhang, J. Miao, Z. Yu, C. Wang, Fully Printed Stretchable Thin-Film Transistors and Integrated Logic Circuits. *ACS Nano* **10**, 11459–11468 (2016).
50. Y.-L. Rao *et al.*, Stretchable Self-Healing Polymeric Dielectrics Cross-Linked Through Metal–Ligand Coordination. *Journal of the American Chemical Society* **138**, 6020–6027 (2016).
51. J. Y. Oh *et al.*, Intrinsically stretchable and healable semiconducting polymer for organic transistors. *Nature* **539**, 411–415 (2016).
52. J. Xu *et al.*, Highly stretchable polymer semiconductor films through the nanoconfinement effect. *Science* **355**, 59–64 (2017).
53. J. H. Koo *et al.*, A vacuum-deposited polymer dielectric for wafer-scale stretchable electronics. *Nature Electronics* **6**, 137–145 (2023).
54. A. Chortos *et al.*, Mechanically Durable and Highly Stretchable Transistors Employing Carbon Nanotube Semiconductor and Electrodes. *Advanced Materials* **28**, 4441–4448 (2016).
55. H. Jiao *et al.*, Intrinsically stretchable all-carbon-nanotube transistors with styrene–ethylene–butylene–styrene as gate dielectrics integrated by photolithography-based process. *RSC Advances* **10**, 8080–8086 (2020).
56. K. Liu *et al.*, Carbon nanotube-based van der Waals heterojunction electrodes for high-performance intrinsically stretchable organic photoelectric transistors. *Giant* **7**, 100060 (2021).
57. N. Liu *et al.*, Ultratransparent and stretchable graphene electrodes. *Science Advances* **3**, e1700159 (2017).
58. A. Chortos *et al.*, Highly Stretchable Transistors Using a Microcracked Organic Semiconductor. *Advanced Materials* **26**, 4253–4259 (2014).
59. Y. Zheng *et al.*, An Intrinsically Stretchable High-Performance Polymer Semiconductor with Low Crystallinity. *Advanced Functional Materials* **29**, 1905340 (2019).
60. Y. Zheng *et al.*, A molecular design approach towards elastic and multifunctional polymer electronics. *Nature Communications* **12**, 5701 (2021).
61. J. Xu *et al.*, Multi-scale ordering in highly stretchable polymer semiconducting films. *Nature Materials* **18**, 594–601 (2019).
62. H. Ren *et al.*, Selection of Insulating Elastomers for High-Performance Intrinsically Stretchable Transistors. *ACS Applied Electronic Materials* **3**, 1458–1467 (2021).
63. C. Lu, W.-Y. Lee, C.-C. Shih, M.-Y. Wen, W.-C. Chen, Stretchable Polymer Dielectrics for Low-Voltage-Driven Field-Effect Transistors. *ACS Applied Materials & Interfaces* **9**, 25522–25532 (2017).
64. C.-C. Shih, W.-Y. Lee, C. Lu, H.-C. Wu, W.-C. Chen, Enhancing the Mechanical Durability of an Organic Field Effect Transistor through a Fluoroelastomer Substrate with a Crosslinking-Induced Self-Wrinkled Structure. *Advanced Electronic Materials* **3**, 1600477 (2017).
65. B. Kang *et al.*, Stretchable Polymer Gate Dielectric with Segmented Elastomeric Network for Organic Soft Electronics. *Chemistry of Materials* **30**, 6353–6360 (2018).

66. H. Ren *et al.*, Synchronously improved stretchability and mobility by tuning the molecular weight for intrinsically stretchable transistors. *Journal of Materials Chemistry C* **8**, 15646–15654 (2020).
67. C. Zhu *et al.*, Stretchable temperature-sensing circuits with strain suppression based on carbon nanotube transistors. *Nature Electronics* **1**, 183–190 (2018).
68. J. Y. Oh *et al.*, Stretchable self-healable semiconducting polymer film for active-matrix strain-sensing array. *Science Advances* **5**, eaav3097 (2019).
69. J. Liu *et al.*, Fully stretchable active-matrix organic light-emitting electrochemical cell array. *Nature Communications* **11**, 3362 (2020).
70. H. Shim *et al.*, Elastic integrated electronics based on a stretchable n-type elastomer–semiconductor–elastomer stack. *Nature Electronics* **6**, 349–359 (2023).

**Acknowledgments:** We thank the Asahi Kasei Corporation for providing SEBS.

**Funding:** This work was partially supported by Army Research Office (grant no. W911NF-23-1-0282). Y.N. is in part supported by a Funai Overseas Scholarship from the Funai Foundation for Information Technology and the ANRI Fellowship. Z.B. is a Chan Zuckerberg Biohub San Francisco investigator and an Arc Institute innovation investigator. Z.B. acknowledges support from the Tianqiao and Chrissy Chen Ideation and Prototyping Lab and Stanford Wearable Electronics Initiative (eWEAR) seed funding. Part of this work was performed at the Stanford Nano Shared Facilities (SNSF), supported by NSF award ECCS-2026822.

**Author contributions:** Y.N. conceived and designed the project and was involved in all aspects, including materials preparation, device fabrication, process development, device modeling, circuit design, layout design, materials characterization, and electrical characterization. D.Z. and K.K.K. contributed to fabrication process development. R.S., J.K., and S.C. contributed to RF measurements. J.A. contributed to AFM measurements, illustrations, and photography. J.C. synthesized the polymers used in the CNT sorting process. H.K. contributed to fabrication and measurement of transistors. H.L. contributed to SEM measurements. Y.N., D.Z., and M.K. analyzed the measurement results. B.M. and Z.B. provided guidance throughout the project. Y.N., J.B.-H.T., B.M., and Z.B. wrote the paper with input and edits from all authors.

**Competing interests:** Stanford University has filed a provisional patent application related to this work.

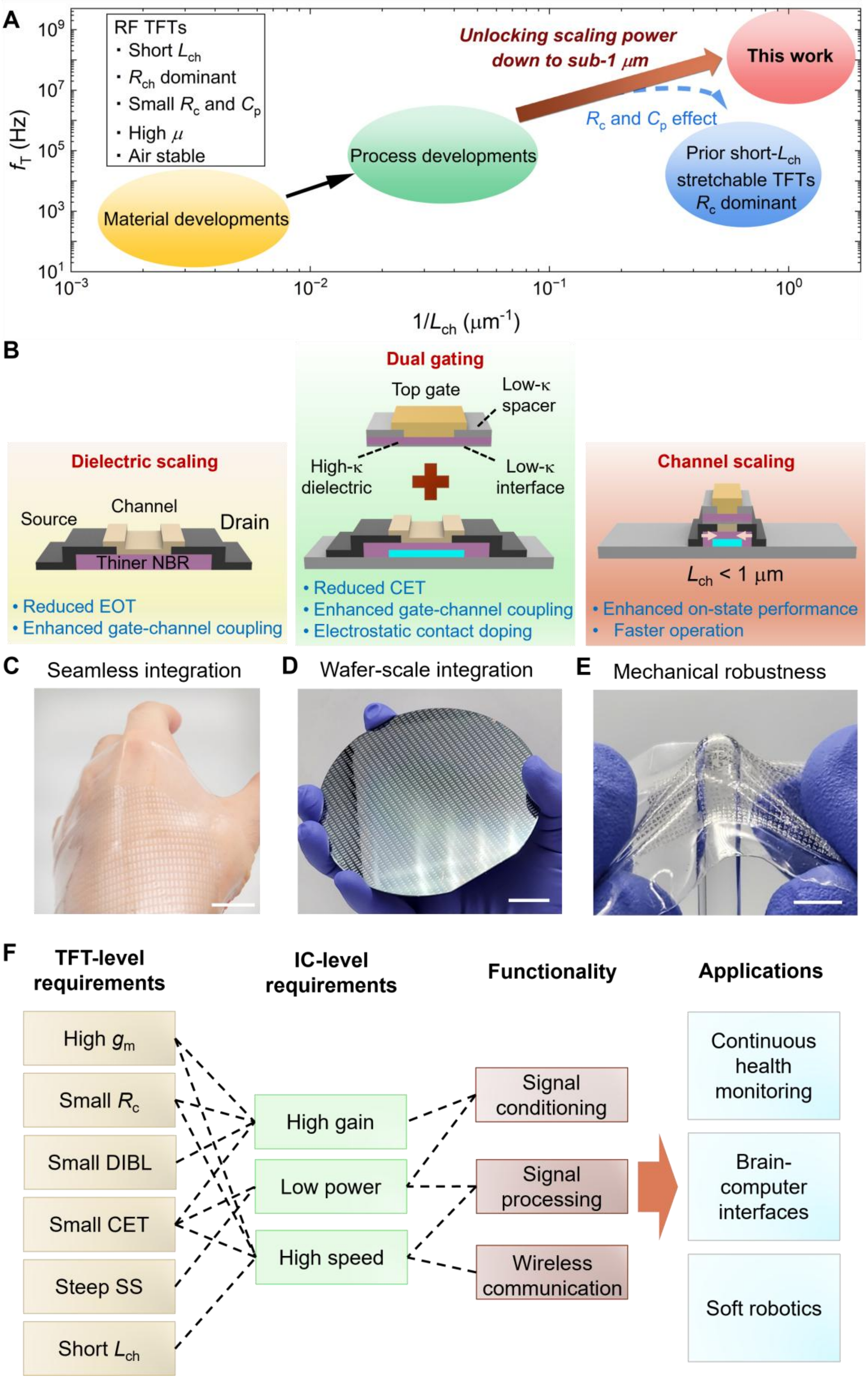

A
$f_T$ (Hz)
$10^9$
$10^7$
$10^5$
$10^3$
$10^1$
$10^{-3}$
$10^{-2}$
$10^{-1}$
$10^0$
$1/L_{ch}$ ($\mu m^{-1}$)
RF TFTs
· Short $L_{ch}$
· $R_{ch}$ dominant
· Small $R_c$ and $C_p$
· High $\mu$
· Air stable
Material developments
Process developments
Unlocking scaling power down to sub-1 $\mu m$
This work
$R_c$ and $C_p$ effect
Prior short-$L_{ch}$ stretchable TFTs $R_c$ dominant
B
Dielectric scaling
Source
Channel
Drain
Thiner NBR
• Reduced EOT
• Enhanced gate-channel coupling
Dual gating
Top gate
Low-κ spacer
High-κ dielectric
Low-κ interface
• Reduced CET
• Enhanced gate-channel coupling
• Electrostatic contact doping
Channel scaling
$L_{ch} < 1$ $\mu m$
• Enhanced on-state performance
• Faster operation
C
Seamless integration
D
Wafer-scale integration
E
Mechanical robustness
F
TFT-level requirements
High $g_m$
Small $R_c$
Small DIBL
Small CET
Steep SS
Short $L_{ch}$
IC-level requirements
High gain
Low power
High speed
Functionality
Signal conditioning
Signal processing
Wireless communication
Applications
Continuous health monitoring
Brain-computer interfaces
Soft robotics

**Fig. 1. Intrinsically stretchable, radiofrequency and energy-efficient transistors and ICs.** (**A**) Conceptual roadmap towards intrinsically stretchable RF transistors through channel-length scaling and contact/parasitic reduction. Although shorter channel lengths are in principle required for RF operation, prior short-channel stretchable TFTs remained limited by contact resistance ($R_c$) and parasitic capacitance ($C_p$), preventing the expected scaling-driven increase in $f_t$. This work overcomes that bottleneck by unlocking the scaling power down to the sub-1-μm regime, where improved electrostatic control together with reduced $R_c$ and $C_p$ through a dual-gate transistor structure enables the first stretchable RF transistors. (**B**) Schematic illustration highlighting the key strategies in this work. The dual-gate device structure is critical in enabling capacitance equivalent thickness (CET) and channel length scaling down, both of which are critical for transistor and circuit operating speed and energy efficiency. (**C**) Photograph of intrinsically stretchable RF transistors and ICs conformally attached to human skin. scale bar: 1 cm. (**D**) Wafer-scale fabrication of intrinsically stretchable transistors; a 4-inch wafer containing more than 3 million devices fabricated on a soft, stretchable substrate. scale bar: 3 cm. (**E**) Intrinsically stretchable transistors under mechanical poking with a glass bar. scale bar: 5 mm. (**F**) Requirements on stretchable TFTs and ICs for enabling key applications, including health monitoring, neural interfaces, and soft robotics.

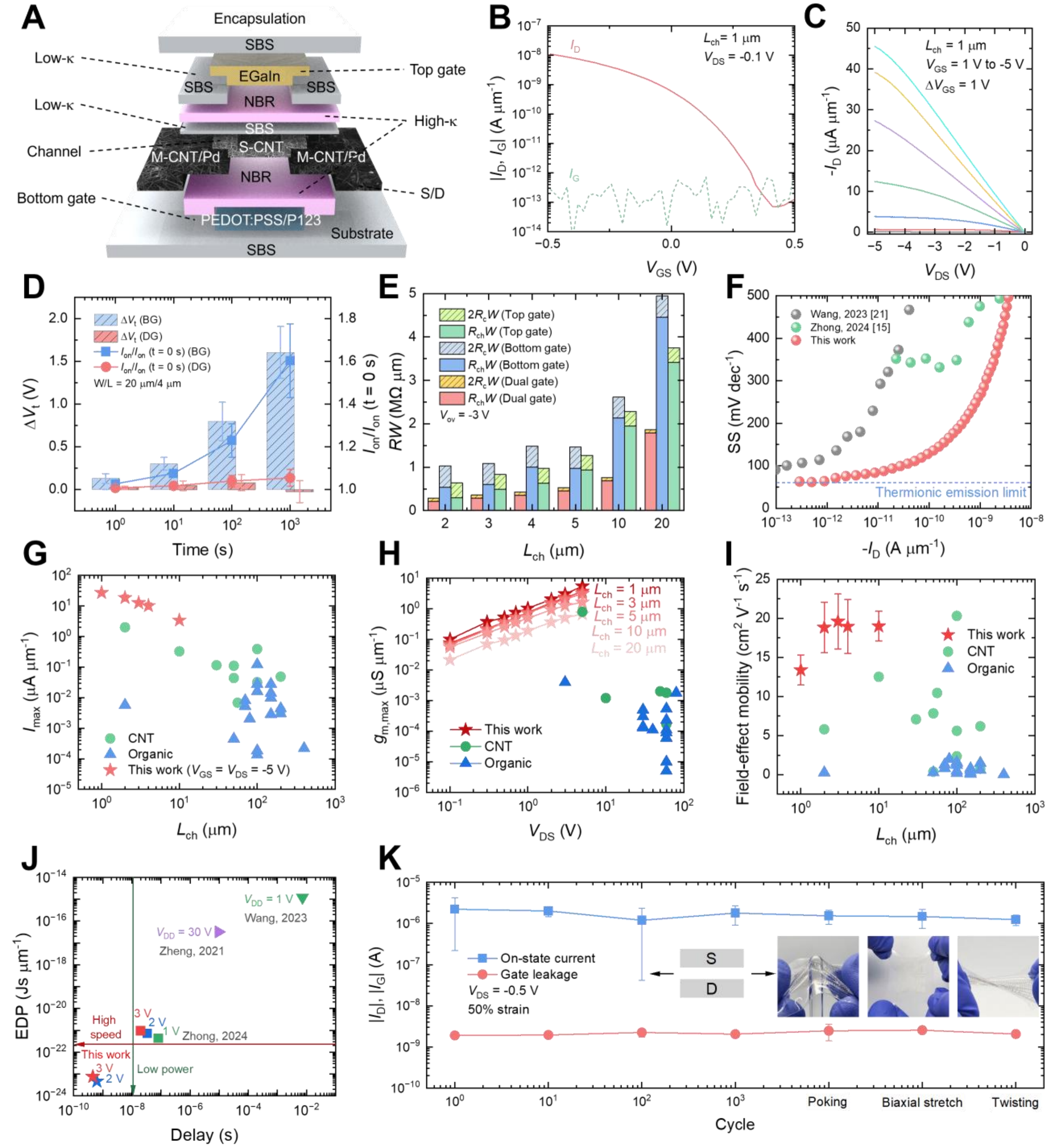

**Fig. 2. High-performance, energy-efficient, and stable intrinsically stretchable CNT transistors.** (**A**) Schematic of an intrinsically stretchable dual-gate CNT transistor with each layer’s functions. (**B** and **C**) Representative transfer (B) and output (C) curves of a 1-μm channel length intrinsically stretchable CNT transistor. (**D**) Comparison of bias stability between bottom-gate and dual-gate transistors. In addition to boosting electrostatics, the EGaIn top gate in dual-gate devices acts as an effective passivation layer, yielding superior stability compared to prior stretchable transistor platforms. (**E**) Contact and channel resistances as a function of channel length for bottom-gate, top-gate, and dual-gate configurations. Dual gating not only enhances electrostatic control but also reduces contact resistance through stronger band bending near the S/D contacts, enabling more efficient carrier injection. (**F**) SS as a function of drain current, showing a record-low value of 67 mV $dec^{-1}$ averaged over an order of magnitude change of drain current—sharper than any previously reported intrinsically stretchable devices by Wang et al. [(*21*)] and Zhong et al. [(*15*)] and approaching the thermionic limit. (**G-I**) Benchmarking of on-current (G), transconductance (H), and field-effect mobility (I). (**J**) Benchmarking of intrinsic delay and energy-delay product (EDP) across generations of intrinsically stretchable transistors. Our devices achieve sub-1 ns delays and EDPs approaching $10^{-24}$ J·s $μm^{-1}$, surpassing all earlier stretchable systems and narrowing the gap to state-of-the-art rigid and flexible technologies. (**K**) Extracted on-state current and gate leakage of intrinsically stretchable transistors at $V_{DS}$ = -0.5 V after repeated stretching at 50% strain (applied perpendicular to the channel) and subsequent sequential deformations including poking, biaxial stretching, and twisting. The error bars in (D) describe the standard error for five in each case. The error bars in (G) and (I) describe the standard error for 55, 97, 40, 53, and 13 devices for 1-μm, 2-μm, 3-μm, 4-μm, and 10-μm channel length transistors, respectively. The error bars in (K) describe the standard error for 3 samples in each case.

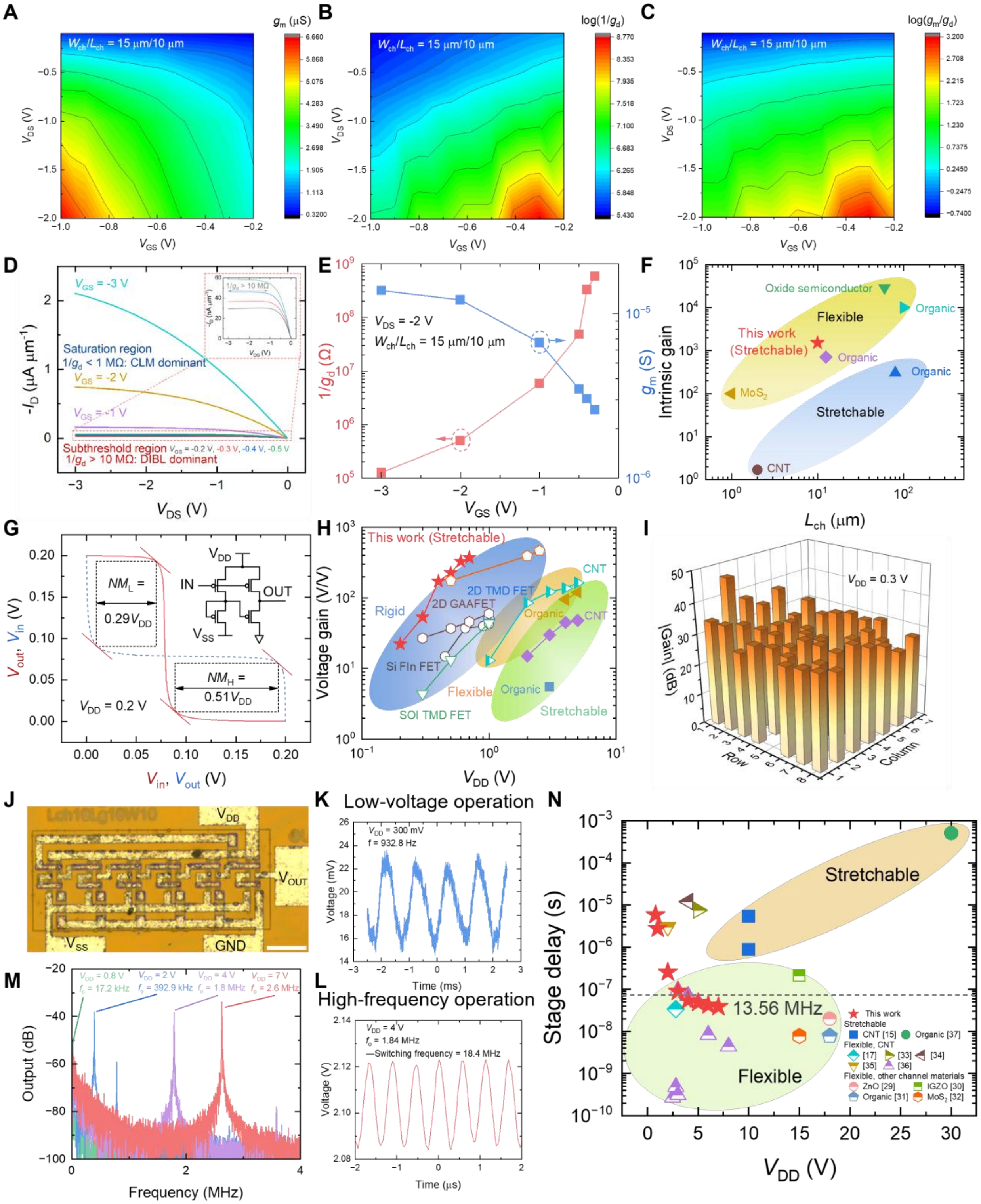

**Fig. 3. Intrinsically stretchable low-power, high-gain, and high-speed ICs.** (**A-C**) Extracted transconductance (A), output resistance (B), and intrinsic gain (C) of intrinsically stretchable dual-gate CNT transistors under various bias conditions. (**D**) Representative output curves showing that output resistance is primarily limited by CLM in the saturation regime, whereas DIBL dominates in the subthreshold regime. (**E**) $V_{GS}$ dependence of output resistance and transconductance,

highlighting orders-of-magnitude enhancement of output resistance in the subthreshold regime and weaker improvements of transconductance in the saturation regime. (**F**) Benchmarking of intrinsic gain, showing record-high values in the subthreshold region and surpassing all prior intrinsically stretchable devices. (**G**) Output characteristics of a stretchable inverter operating at 200 mV with sufficient noise margin, representing the lowest supply voltage reported for any stretchable circuit. The corresponding circuit diagram is shown in the inset. (**H**) Benchmarking of inverter voltage gain, showing—for the first time—that intrinsically stretchable circuits achieve performance comparable to state-of-the-art rigid technologies. (**I**) Statistical distribution of inverter gain at 300 mV supply voltage for 56 inverters fabricated in one batch. (**J-M**), OM images (J) output waveforms (K and L) of intrinsically stretchable ROs. scale bar: 200 μm (J). (**N**) Benchmarking of ring oscillator stage delay, showing reliable operation above 13.56 MHz—the first demonstration of stretchable circuits exceeding the RFID/NFC frequency standard.

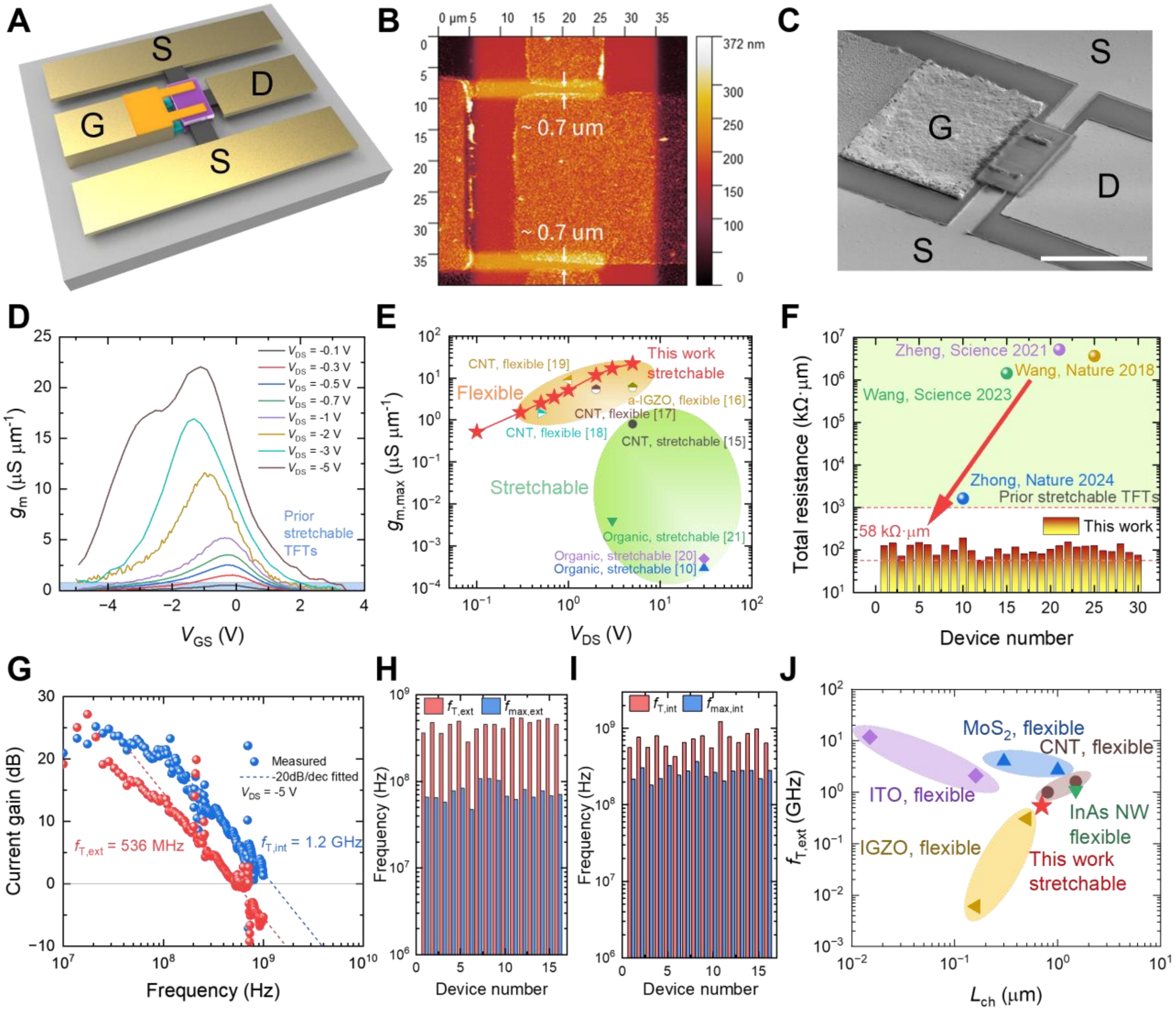

**Fig. 4. Intrinsically stretchable radiofrequency transistors.** (**A-C**) Device schematics (A), AFM image (B), and SEM image (C) of intrinsically stretchable RF transistors. scale bar: 50 µm (C). (**D**) Transconductance of a representative transistor with ~700-nm channel length as a function of gate voltage. (**E**) Benchmarking of transconductance, showing—for the first time—that intrinsically stretchable transistors achieve on-state performance on par with state-of-the-art flexible counterparts(*16-19*). (**F**) Benchmarking of total resistance across reported intrinsically stretchable transistors(*10, 15, 20, 21*), demonstrating more than an order-of-magnitude reduction in our short-channel dual-gate design. (**G**) A representative measured current gain of a stretchable RF transistor with ~700-nm channel length. (**H**) Statistical distribution of extrinsic cutoff frequency and maximum oscillation frequency of ~700-nm channel length RF transistors, confirming reproducibility of high-frequency performance across 16 devices. (**I**) Statistical distribution of intrinsic cutoff frequency, confirming reproducibility of high-frequency performance across 16 devices. (**J**) Benchmarking of stretchable/flexible RF transistors, showing our RF transistors show comparable performance with flexible RF transistors (*37-46*).